\documentclass[aip,jcp,preprint,floatfix,superscriptaddress]{revtex4-2}

\usepackage{graphicx}
\usepackage{xcolor}
\usepackage{amsmath}
\usepackage{amssymb}
\usepackage{booktabs}
\usepackage{tabularx}
\usepackage[normalem]{ulem}

\begin{document}

\title{A Hidden-Order Perspective on Polyamorphism in CuZr Metallic Glasses}

\author{Xiaodong Yang}
\thanks{These two authors contributed equally to this work.}
\affiliation{Institute of Nonequilibrium Systems, School of Systems Science, Beijing Normal University, Beijing 100875, China}
\author{Lin Ma}
\thanks{These two authors contributed equally to this work.}
\affiliation{Institute of Nonequilibrium Systems, School of Systems Science, Beijing Normal University, Beijing 100875, China}
\author{Xinjia Zhou}
\affiliation{Institute of Nonequilibrium Systems, School of Systems Science, Beijing Normal University, Beijing 100875, China}
\author{Zhen Wei Wu}
\email{zwwu@dimst.ac.cn}
\affiliation{Dongguan Institute of Materials Science and Technology, Chinese Academy of Sciences, Dongguan 523808, China}
\affiliation{Institute of Nonequilibrium Systems, School of Systems Science, Beijing Normal University, Beijing 100875, China}

\date{\today}

\begin{abstract}

Detecting structural polyamorphism in highly coordinated amorphous materials, including metallic glasses, remains challenging because the associated transformations can be subtle and are often obscured by apparently smooth densification. Using molecular dynamics simulations of a prototypical CuZr metallic glass former, we identify a pronounced reconfiguration of the medium-range atomic structure by tracking the pressure evolution of radial correlation features and angular-order metrics. Under compression, the second peak of the Cu--Zr pair correlation broadens and resolves into two branches, revealing a redistribution of second-neighbor distances that cannot be explained by uniform contraction. This radial reorganization is accompanied by a selective reduction in angular order linked to tetrahedral symmetry. The weakening primarily reflects decreased coherence of these local motifs across different atomic environments, whereas the dense-packing–related angular background remains relatively stable, indicating a coupled radial–angular transformation within the medium-range network. During decompression, both radial and angular descriptors exhibit hysteresis that becomes more pronounced with increasing temperature, revealing a structural memory of the pressure history. These results demonstrate that medium-range order and its path dependence can reveal polyamorphic structural responses that are not readily inferred from bulk density alone, thereby providing microscopic insight into amorphous–amorphous transitions in densely packed glasses.

\end{abstract}

\maketitle

\section{Introduction}

Glasses combine a solid-like mechanical response with the absence of long-range translational order. This structural disorder gives rise to properties distinct from those of crystalline solids~\cite{kittel2005introduction, wang2004bulk}, but it also makes atomic-scale structural changes under temperature and pressure difficult to identify. In particular, the relevant signatures may reside beyond the nearest-neighbor shell~\cite{sheng2006atomic} and remain weak or even invisible in macroscopic observables such as density. This challenge is particularly acute in investigations of polyamorphism in metallic glasses (MGs), where the microscopic mechanisms and structural signatures associated with amorphous–amorphous (A--A) transformations may vary substantially across systems and consequently remain central unresolved questions~\cite{machon2014pressure,tanaka2020liquid}. A--A transitions have been reported in multiple metallic-glass families and are characterized by discernible structural reorganizations coupled to distinct macroscopic responses. For instance, Ce-based MGs exhibit a pronounced A--A transition involving a substantial volume collapse and an accompanying localization-to-delocalization crossover of the $4f$ electrons~\cite{zeng2010origin}, rather than a purely structural transformation driven by atomic rearrangements~\cite{luo2015hierarchical}. By contrast, other multicomponent MGs often display a more continuous A-A evolution without a sharp density discontinuity~\cite{luo2015hierarchical,cao2024continuous,luan2022highentropy}. Pressure-induced polyamorphic transformations have also been reported in transition-metal-based MGs, including Pd-Ni-P alloys~\cite{du2019polyamorphic}. More recently, a polyamorphism-like transition upon heating was observed in CuZr-based MGs and associated with changes in medium-range order~\cite{zhang2026competing}. Likewise, high-pressure measurements on Zr-Ni MGs have shown that substantial atomic-scale structural rearrangements can accompany continuous densification without an obvious volume discontinuity~\cite{xu2024pressure}. Further complicating the picture, pressure may alter the structure and dynamics of MGs~\cite{hu2017pressure} without inducing a polyamorphic transition, instead promoting processes such as crystallization or mechanical rejuvenation~\cite{wu2015crystallization,phan2021theory,pan2018extreme,cui2022rejuvenation}. These observations raise a fundamental question: how can pressure-induced polyamorphic responses in densely packed metallic glasses be identified when conventional thermodynamic observables and short-range structural measures remain inconclusive? More generally, they highlight the need to characterize changes in atomic packing beyond the nearest-neighbor scale, particularly the evolution of medium-range order~\cite{wu2015relationship}, in order to identify polyamorphic transformations and elucidate their microscopic origin.

Characterizing this medium-range evolution requires considering how local coordination environments are connected and spatially organized beyond the first-neighbor shell~\cite{sheng2006atomic,zhou2025graph,fan2026rethinking}. Icosahedral clusters provide a well-studied example: their connections are closely related to relaxation in glass-forming liquids~\cite{wu2013correlation,wu2018stretched,zhou2025graph}, and their overall connectivity is associated with resistance to crystallization~\cite{ma2024unveiling}. Medium-range organization also encompasses geometric features that are not captured by descriptions based solely on icosahedral connectivity. Three-dimensional atomic imaging has revealed arrangements of connected local structural units with crystal-like geometry~\cite{yang2021determining}. These findings motivate a broader characterization of medium-range packing, capable of resolving changes in both the distances between atoms and their spatial arrangement without relying on a single type of local motif.

Radial pair correlations provide a natural starting point for characterizing this packing geometry. In multicomponent metallic glasses, however, conventional x-ray diffraction combines contributions from different atomic pairs, which can obscure their distinct structural responses. Phase differences between element-centered radial oscillations can further suppress the amplitude of the total pair distribution function, obscuring correlations that remain pronounced around individual elements~\cite{ryu2025medium}. Experimentally constrained structural modeling and atomistic simulations help separate these contributions and distinguish changes in packing from overall compression. In equimolar CuZr metallic glass, high-pressure scattering combined with empirical potential structure refinement has revealed different contraction rates for different atomic-pair distances, indicating heterogeneous rearrangements during densification~\cite{luo2022synchrotron}. Scaling radial peak positions by the first-neighbor distance further allows changes in relative packing geometry to be distinguished from a uniform contraction of the structure. This approach has identified medium-range packing features associated with characteristic geometric length scales of crystals~\cite{wu2015hidden, cai2026ceramic}.

Even these chemically resolved pair correlations retain only radial information and average over the angular arrangement of atoms. Four-point correlations extend this description by resolving angular organization at different radial distances~\cite{zhang2020revealing}. They have revealed medium-range orientational changes in silicate glass-forming systems that were not resolved by conventional two-point correlators~\cite{zhang2024revealing}, and have linked angular structure to dynamic crossovers when combined with information on particle motion~\cite{mishra2026anisotropic}. Combining radial and angular analyses therefore offers a way to determine how medium-range packing reorganizes under certain physical conditions, including angular rearrangements that are not resolved by radial correlations alone.

In this work, we use molecular dynamics (MD) simulations to investigate pressure-induced medium-range structural reorganization in $\mathrm{Cu}_{50}\mathrm{Zr}_{50}$ metallic glass under hydrostatic compression up to $24~\mathrm{GPa}$. We combine scaled partial pair correlations with four-point angular metrics to characterize changes in radial packing and orientational organization. Despite smooth densification, the Cu--Zr second peak develops two subpeaks approaching characteristic crystal-related distance ratios, accompanied by a pronounced decrease in the third-order angular component and comparatively little change in the sixth-order component. A local-global decomposition attributes the decrease in the average third-order signal mainly to reduced ``alignment'' among local angular patterns. Together with temperature-dependent structural hysteresis upon compression and decompression, these findings identify a pressure-driven reorganization of medium-range order and its structural memory, providing microscopic signatures with which to test for polyamorphism in metallic glasses that densify smoothly.

This paper is organized as follows: Section~II describes the Cu$_{50}$Zr$_{50}$ glass model and the simulation protocols for compression and decompression. In Sec.~III, we first examine how the radial structure evolves under compression using scaled partial pair correlation functions, then characterize changes in angular order using four-point density correlations. We conclude the section by comparing the compression and decompression paths to assess structural hysteresis. Section~IV discusses these findings in the context of earlier work and considers their implications for identifying polyamorphism in densely packed amorphous solids such as the metallic glass studied here.

\section{Model and Methods}

MD simulations were conducted for a Cu$_{50}$Zr$_{50}$ metallic glass system using the LAMMPS package~\cite{plimpton1995fast}. The system consists of 10,000 atoms initially distributed randomly within a cubic simulation box with periodic boundary conditions. Interatomic interactions were described using a realistic embedded-atom method potential~\cite{mendelev2007using}. All MD simulations employed a time step of 2 fs. An initial liquid configuration was equilibrated at $T=2000$~K in the {\it NPT} ensemble at $P=0$ using a Nos\'{e}--Hoover thermostat and barostat. To improve the statistical sampling of glass configurations, we collected 20 statistically independent liquid configurations at intervals of 200 ps from a 4 ns trajectory of the equilibrated liquid at $T=2000$~K. Each configuration was then quenched to the target temperature at $T=$ 10, 100, 200, and 300~K with a cooling rate of $10^{12}$ K/s under $P=0$ and relaxed for an additional 2 ns. For compression simulations, the resulting zero-pressure glass samples were subjected directly to a series of target pressures from 0 GPa to 24 GPa with a increment of 2 GPa. At each pressure, the system was first relaxed for 2 ns and then simulated for an additional 2 ns, during which 200 configurations were saved for subsequent structural analysis. Decompression simulations were initiated from the 24 GPa configurations corresponding to each sample and employed the same relaxation and sampling protocol at each target pressure and temperature. The average structure of the glass was characterized using the pair correlation function $g(r)$,
\begin{equation}
    g(r)=\frac{V}{4\pi r^2 N^2}
    \sum_{i=1}^{N}\sum_{\substack{j=1\\j\ne i}}^{N}
    \delta\!\left(r-|\mathbf r_i-\mathbf r_j|\right)~,
\end{equation}
where $N$ is the total number of atoms and $V$ is the system volume. To distinguish correlations between different atomic species, we also calculated the partial $g_{ab}(r)$,
\begin{equation}
    g_{ab}(r)=\frac{V}{4\pi r^2 N_aN_b}
    \sum_{i\in a}\sum_{\substack{j\in b\\j\ne i}}
    \delta\!\left(r-|\mathbf r_i-\mathbf r_j|\right)~,
\end{equation}
where $N_a$ and $N_b$ are the numbers of atoms of species $a$ and $b$, respectively. The condition $j\ne i$ excludes self-correlations for $a=b$ and is automatically satisfied for $a\ne b$. Unless otherwise stated, all physical quantities reported in this work were averaged over configurations and independent samples.

\section{Results}

\subsection{Radial Two-body Density Observables}

\begin{figure*}[htbp]
\centering
\includegraphics[width=0.9\linewidth]{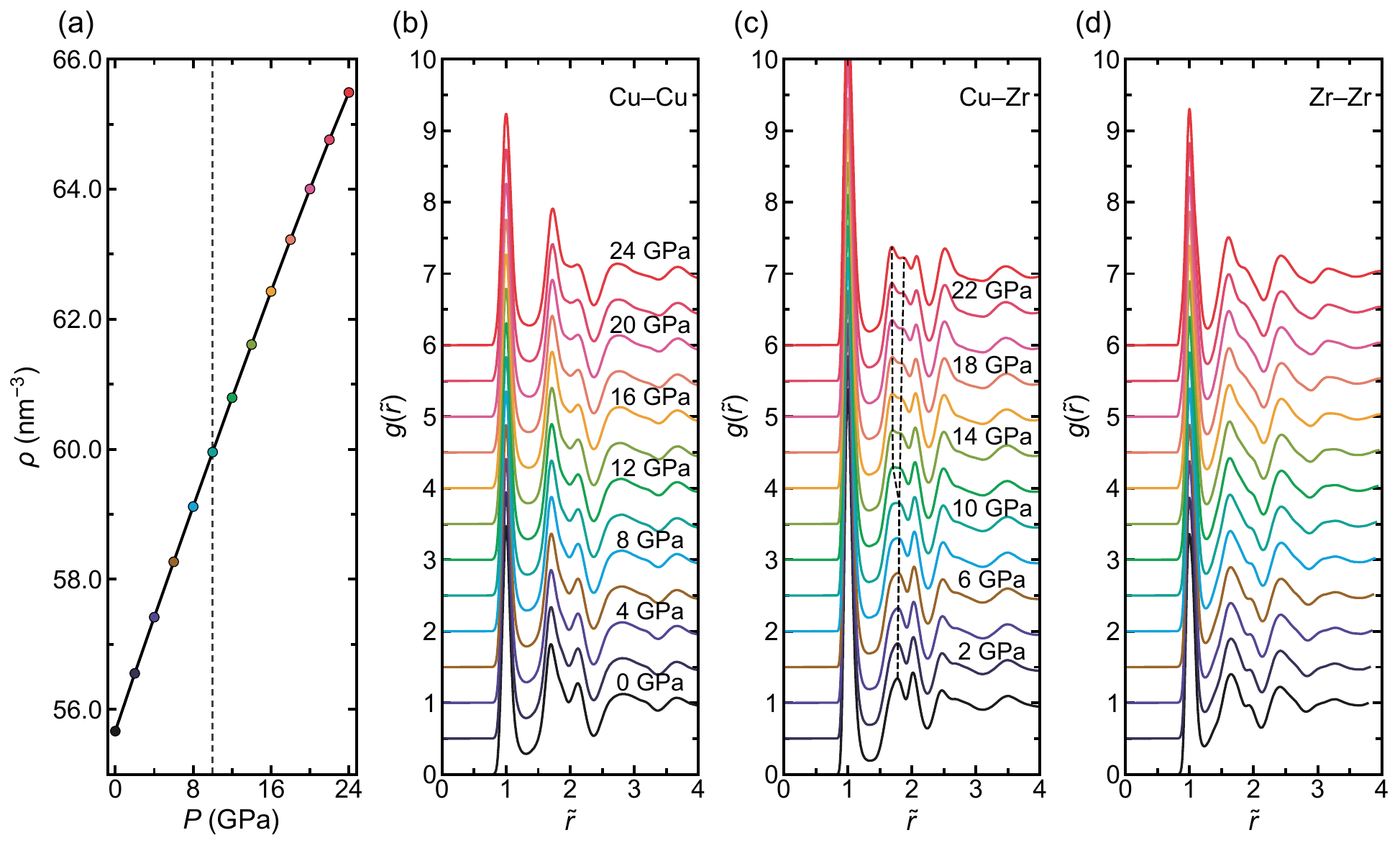}
\caption{Pressure dependence of the atomic number density and scaled pair correlation functions. (a) Atomic number density as a function of pressure during compression at $T=300$~K. The point colors indicate increasing pressure, and the vertical dashed line at 10~GPa marks the approximate onset of broadening of the Cu--Zr second peak. (b)–(d) Scaled partial pair correlation functions $g(\tilde r)$ for (b) Cu--Cu, (c) Cu--Zr, and (d) Zr--Zr at $T=$ 300~K and pressures from 0 to 24~GPa. Colors progress from low to high pressure, with alternate pressures labeled in (b) and (c). The 0~GPa curves are unshifted, and successive curves are vertically offset by 0.5 for clarity. The black dashed guides in (c) trace the maxima of the Cu--Zr second peak, which broadens near 10~GPa and splits into two resolvable branches at 12~GPa.}
\label{fig:density-scaled-rdf-300k}
\end{figure*}

Figure~\ref{fig:density-scaled-rdf-300k}(a) shows the evolution of the atomic number density of Cu$_{50}$Zr$_{50}$ glass under compression at $T=300$~K. The density increases smoothly over the pressure range of $P=0-24$~GPa, with no apparent discontinuities or anomalies. At the microscopic level, this densification is accompanied by a systematic shift of the prominent peaks in the Cu--Cu, Cu--Zr, and Zr--Zr pair correlation functions $g(r)$ toward smaller distances. The corresponding peak positions, $r_i$ ($i=1,\dots,5$), are listed in Appendix, Tables~\ref{tab:supp-300k-cucu-peaks}--\ref{tab:supp-300k-zrzr-peaks}. Although these observations establish the overall contraction of the atomic network, they do not determine whether its structure is preserved upon compression. A smooth evolution of the macroscopic density can still accommodate rearrangements of local packing environments and changes in the spatial correlations extending over several coordination shells~\cite{luo2022synchrotron, xu2024pressure}.

To examine how the atomic packing evolves within this continuously densifying network, we separate changes in the relative arrangement of coordination shells from the overall reduction in interatomic distances. Following the analysis of Refs.~\cite{liu2010Metallic,wu2015hidden}, we take the first-neighbor peak position $r_1$ of each partial $g(r)$ as the corresponding local length scale and express $g(r)$ in terms of the reduced distance $\tilde r=r/r_1$. If compression merely produced a uniform contraction, the coordination-shell peaks would retain their positions and shapes in these reduced coordinates, and the curves at different pressures would collapse. Departures from this collapse therefore indicate that the structure evolves beyond a simple rescaling of interatomic distances. The scaled pair correlation functions $g(\tilde r)$ presented in Fig.~\ref{fig:density-scaled-rdf-300k}(b)–(d) thus allow pressure-induced changes in medium-range correlations to be examined relative to the evolving nearest-neighbor separation.

We next demonstrate that the reduced peak positions reveal distinct, pair-dependent responses to compression. For $g_{\rm CuCu}(r)$, panel b, the pressure dependence of $\tilde r_i=r_i/r_1$ is modest but varies systematically among the peaks. Over the pressure range investigated, $\tilde r_2$ increases gradually by approximately 2\%, whereas $\tilde r_3$ and $\tilde r_5$ remain nearly constant and $\tilde r_4$ decreases by approximately 4\%. These trends indicate that compression does not simply rescale all characteristic distances by the same factor. Although both the first- and second-shell distances decrease in absolute terms, the fractional contraction of the second shell is smaller, causing $\tilde r_2=r_2/r_1$ to increase. The fourth shell, by contrast, contracts more strongly relative to the first, while the third- and fifth-peak distances approximately follow the first-neighbor length scale. A more pronounced evolution is observed for $g_{\rm CuZr}(r)$. As shown in panel c, the reduced positions $\tilde r_3$ and $\tilde r_4$ increase continuously by approximately 3\% and 2\%, respectively, while $\tilde r_5$ decreases slightly, by approximately 1\%. Beyond these shifts, the most striking change occurs in the shape of the second peak. Around $P\simeq$ 10~GPa, this peak begins to broaden and subsequently splits into two resolvable peaks at higher pressures. This evolution, which is examined quantitatively below, reveals a change in the second-shell correlation profile beyond a simple displacement of its characteristic distance. The Zr--Zr correlations exhibit a different pattern (panel d). Upon compression, $\tilde r_2$ decreases by approximately 2\%, whereas $\tilde r_4$ increases by approximately 1\%. The third peak remains at nearly the same reduced position while becoming more shoulder-like above $P \sim 8$~GPa. The fifth peak instead displays two distinct regimes: its reduced position remains nearly constant up to 12~GPa, then decreases rapidly before approaching a new plateau at higher pressures. These observations show that the smooth macroscopic densification is accompanied by changes in pair correlations that depend on both chemical species and radial distance. Detailed values of the reduced peak positions are provided in Appendix~\ref{app:scaled-rdf-peak-positions}.

\begin{figure*}[htbp]
\centering
\includegraphics[width=0.9\linewidth]{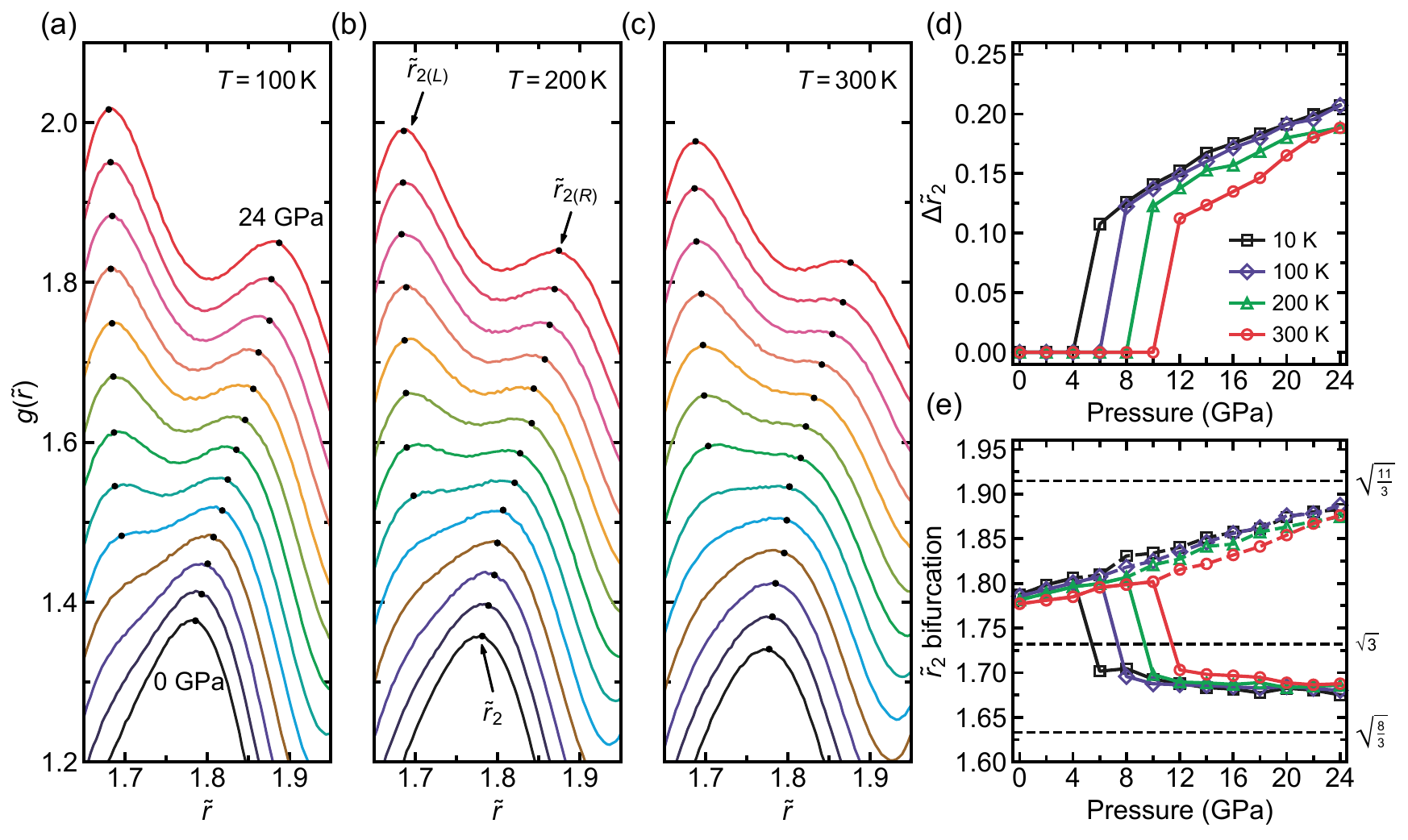}
\caption{Pressure-induced splitting of the Cu--Zr second peak at different temperatures. (a)–(c) Scaled partial pair correlation functions $g_{\rm CuZr}(\tilde r)$ near the second peak at (a) $T=$ 100~K, (b) 200~K, and (c) 300~K, for pressures from 0 to 24~GPa. Black dots mark the second-peak maximum, $\tilde r_2$, at low pressure and the two maxima, $\tilde r_{2(L)}$ and $\tilde r_{2(R)}$, after splitting. (d) Separation between the two branches at $T=$ 10, 100, 200, and 300~K. The separation is defined as $\Delta\tilde r_2=\tilde r_{2(R)} - \tilde r_{2(L)}$ when two maxima are resolved and set to zero for a single peak. (e) Pressure evolution of the second-peak position and its two branches at the same temperatures. Horizontal dashed lines indicate the characteristic distance ratios $\sqrt{3}$, $\sqrt{8/3}$, and $\sqrt{11/3}$ in ideal crystal lattices.}
\label{fig:cuzr-bifurcation-temperature}
\end{figure*}

To quantify the pressure-induced evolution of the Cu--Zr second-shell correlation profile, we examine the splitting of the second peak in $g_{\rm CuZr}(\tilde r)$ at $T=$ 100~K, 200~K, and 300~K (Fig.~\ref{fig:cuzr-bifurcation-temperature}(a--c)). At low pressures, the peak appears as a single maximum and becomes increasingly broad or asymmetric upon compression. Above a temperature-dependent pressure, it develops into two distinguishable maxima. We denote their reduced positions by $\tilde r_{2(L)}$ and $\tilde r_{2(R)}$ for the left and right branches, respectively. The progressive separation of these features provides a means of characterizing changes in second-shell packing beyond a shift in the position of a single peak. We quantify this separation by $\Delta\tilde r_2=\tilde r_{2(R)}-\tilde r_{2(L)}$, whose pressure dependence is shown in Fig.~\ref{fig:cuzr-bifurcation-temperature}(d) for temperatures from 10 to 300~K. At 100~K, the two branches are first resolved at 8~GPa, and their separation subsequently increases from approximately 0.12 to 0.21 with further compression. Similar behavior is observed at the other temperatures, including 10~K, with the pressure at which the branches become distinguishable shifting to higher values as temperature increases. Figure~\ref{fig:cuzr-bifurcation-temperature}(e) follows the position of the original peak and, beyond the bifurcation, the positions of the two branches. At 100~K, the reduced peak position remains close to 1.8 up to 6~GPa. At 8~GPa, the left branch appears near 1.7 and subsequently shifts slightly toward smaller reduced distances, whereas the right branch moves toward larger distances and reaches approximately 1.9 at 24~GPa. The corresponding peak-position data at $T=$ 10, 100, 200, and 300~K display the same overall evolution, with the pressure at which the splitting becomes resolved increasing with temperature.

The splitting of the second peak in metallic-glass pair correlations has been associated with different connections between local atomic clusters, indicating that its profile contains information about packing beyond the first-neighbor shell~\cite{pan2011origin}. To place the present evolution in a geometric context, we compare the reduced peak positions with characteristic distance ratios in ideal crystals~\cite{wu2015hidden}. Before splitting, the second peak lies in the vicinity of the FCC-related scale $\sqrt{3}$. Upon compression, the left and right branches move toward $\sqrt{8/3}$ and $\sqrt{11/3}$, respectively, which occur in the characteristic distance sequences of BCC/HCP crystals~\cite{wu2015hidden}. Related correspondences between amorphous packing and crystalline length scales have also been discussed experimentally~\cite{yang2021determining,cai2026ceramic}. These comparisons provide geometric benchmarks rather than identifying a particular crystal-like structure. They suggest that the pressure-driven redistribution of second-shell distances may be accompanied by a change in the symmetry of the surrounding atomic arrangements, and below we will show that this is indeed the case.

\subsection{Angular Four-point Metrics}

To examine whether the second-shell redistribution in $g_{\rm CuZr}(\tilde r)$ has an angular counterpart, we follow the approach of Ref.~\onlinecite{zhang2020revealing} and construct a local coordinate system from three neighboring atoms. For each central Cu or Zr atom, a neighboring Cu atom defines the $z$-axis, while a neighboring Zr atom fixes the $xz$-plane. Averaging the density distributions in these local reference frames over all eligible neighboring triplets yields the chemical-resolved  three-dimensional density $\rho(\theta,\phi,\tilde r\{=r/r_1\})$. This four-point description reveals angular correlations that are lost upon spherical averaging in the conventional pair correlators~\cite{zhang2020revealing,yuan2021connecting,singh2023intermediate,zhang2024revealing,zhang2025symmetry,yuan2025amorphous,mishra2026anisotropic,zhang2026emergent}. We quantify the angular structure through the spherical-harmonic spectrum
\begin{equation}
S_{\rho}(\ell,\tilde r)=
\left[
\frac{1}{2\ell+1}
\sum_{m=-\ell}^{\ell}
\left|\rho_{\ell}^{m}(\tilde r)\right|^2
\right]^{1/2},
\end{equation}
where $\rho_{\ell}^{m}(\tilde r)=\int_0^{2\pi}d\phi\int_0^\pi d\theta\,\sin\theta\,\rho(\theta,\phi,\tilde r)Y_{\ell}^{m*}(\theta,\phi)$ and $Y_{\ell}^{m*}$ is the complex conjugate of the spherical harmonic of degree $\ell$ and order $m$. Thus, $S_{\rho}$ is the square root of the angular power spectrum; for $\ell>0$, it measures the amplitude of the corresponding anisotropic component of the density distribution. In the partial spectra $S_{\rho}^{ab}$, the first and second species labels denote the central atom and the atoms whose density is measured, respectively.

\begin{figure}[htbp]
\centering
\includegraphics[width=0.9\linewidth]{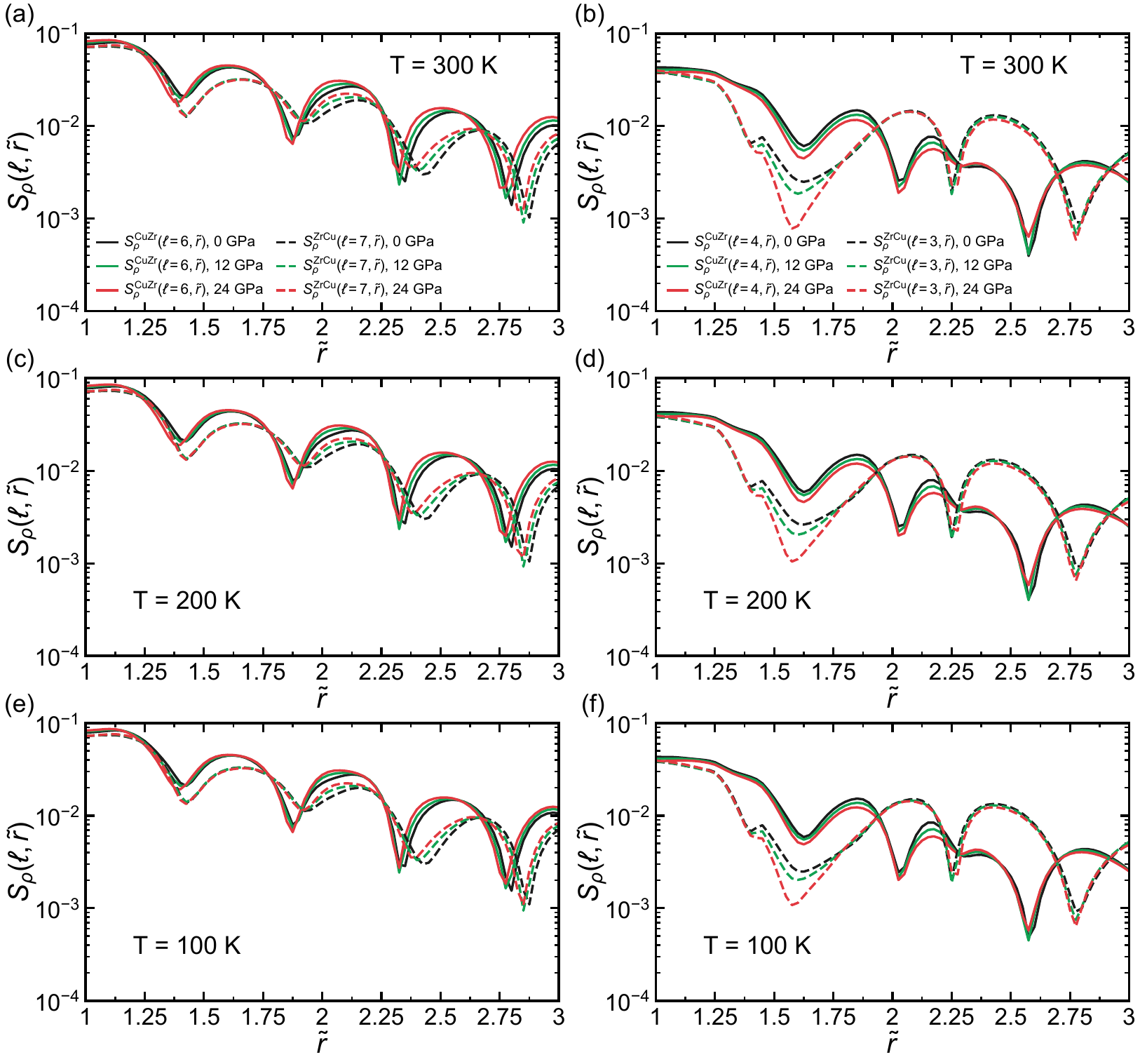}
\caption{Pressure dependence of the partial angular spectra at (a,b) $T=300$~K, (c,d) $T=200$~K, and (e,f) $T=100$~K. Panels (a,c,e) show $S_{\rho}^{\rm CuZr}(6,\tilde r)$ (solid lines) and $S_{\rho}^{\rm ZrCu}(7,\tilde r)$ (dashed lines), while panels (b,d,f) show $S_{\rho}^{\rm CuZr}(4,\tilde r)$ (solid lines) and $S_{\rho}^{\rm ZrCu}(3,\tilde r)$ (dashed lines). Black, green, and red lines correspond to $P=0$, 12, and 24~GPa, respectively. Here, $\tilde r=r/r_1$; the first and second species labels denote the central atom and the atoms contributing to the density, respectively.}
\label{fig:hidden-angular-spectrum}
\end{figure}

We first examine several harmonic degrees without assuming a particular local symmetry. At $T=300$~K, $S_{\rho}^{\rm CuZr}(\ell,\tilde r)$ is dominated by the $\ell=6$ component over most of the distances considered, consistent with the well-established picture that icosahedral ordering is a characteristic structural motif in metallic glasses. For $S_{\rho}^{\rm ZrCu}(\ell,\tilde r)$, however, the strongest component occurs at $\ell=7$ (Fig.~\ref{fig:hidden-angular-spectrum}(a)). This difference highlights the coupling between chemical identity and angular organization: exchanging the central and surrounding species changes the dominant harmonic component, although the corresponding radial PCFs do not distinguish these two species-centered descriptions. The contrasting behavior of $S_{\rho}^{\rm ZrCu}(7,\tilde r)$ and $S_{\rho}^{\rm CuZr}(6,\tilde r)$ may reflect the chemically distinct arrangements of Cu and Zr atoms within the same local structural motifs. In a binary system, a spatial transformation that relates two geometric arrangements may also involve an exchange of the chemical labels. Because the two partial four-point density correlation functions retain the chemical identity of the atoms defining the reference frame and the surrounding density, they can distinguish angular features associated with these different arrangements. Such chemically resolved angular information is not accessible from conventional two-body pair correlation functions. Both dominant components depend only weakly on pressure, suggesting that the strongest angular features persist during compression. This behavior differs from the pronounced pressure-induced changes in medium-range symmetry reported for open-network silica glass~\cite{zhang2025symmetry}.

The clearest angular response to compression instead appears in the weaker $\ell=3$ component of the Zr-centered Cu density (Fig.~\ref{fig:hidden-angular-spectrum}(b)). Its minimum near $\tilde r\approx1.6$ becomes markedly deeper and moves toward smaller $\tilde r$ as pressure increases, whereas the subsequent maximum changes relatively little. The corresponding $S_{\rho}^{\rm CuZr}(4,\tilde r)$ also decreases near $\tilde r\approx1.6$, but its pressure dependence is less pronounced. The suppression occurs in the same radial range as the second-shell redistribution in $g_{\rm CuZr}(\tilde r)$, revealing an angular counterpart to the radial structural evolution. Specifically, compression reduces the $\ell=3$ contribution to the averaged Zr-centered Cu density in this region. The same qualitative trends are observed at $T=200$~K (Fig.~\ref{fig:hidden-angular-spectrum}(c,d)) and $T=100$~K (Fig.~\ref{fig:hidden-angular-spectrum}(e,f)). The weak pressure dependence of the dominant components and the pronounced suppression of the $\ell=3$ component therefore persist across all three temperatures.

\begin{figure}[htbp]
\centering
\includegraphics[width=0.95\linewidth]{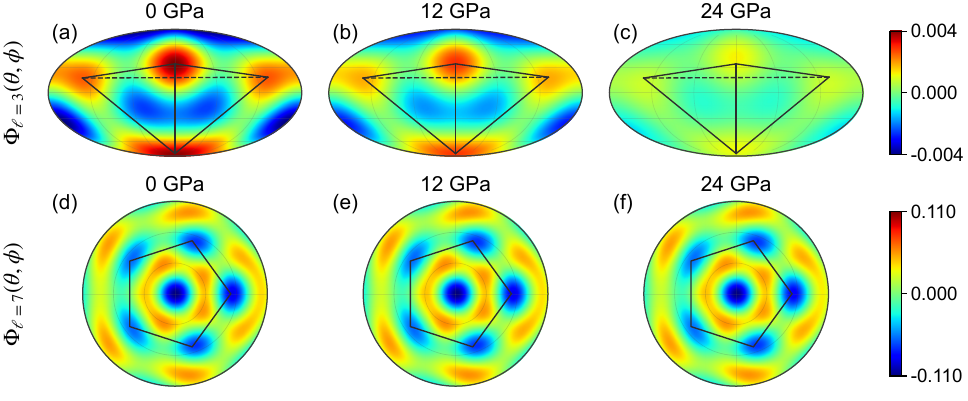}
\caption{Pressure evolution of the reconstructed angular components of the Zr-centered Cu density at $T=300$~K and a fixed reduced distance $\tilde r_c=1.6$. (a--c) The $\ell=3$ component, $\Phi_3(\theta,\phi)$, displayed in a full-sphere Mollweide projection. (d--f) The $\ell=7$ component, $\Phi_7(\theta,\phi)$, displayed in a northern-hemisphere azimuthal equidistant projection. The left, middle, and right columns correspond to $P=0$, 12, and 24~GPa, respectively. The two projection methods are chosen to make the respective angular patterns easier to visualize. The black lines are guides to the eye, highlighting the tetrahedral-like pattern in (a--c) and the fivefold-like arrangement in (d--f).}
\label{fig:mollweide-no-threshold}
\end{figure}

Changes in a weaker harmonic component can be obscured in plots of the full density distribution by the much stronger contributions from other degrees. To isolate their angular signature, we reconstruct the degree-$\ell$ component of the Zr-centered density distribution of Cu at a fixed reduced distance $\tilde r_c=1.6$, close to the minimum in $S_{\rho}^{\rm ZrCu}(3,\tilde r)$:
\begin{equation}
\Phi_{\ell}(\theta,\phi)=
\operatorname{Re}\!\left[
\sum_{m=-\ell}^{\ell}
\rho_{\ell}^{m}(\tilde r_c)
Y_{\ell}^{m}(\theta,\phi)
\right],
\end{equation}
where $\operatorname{Re}[\cdot]$ denotes the real part. Figure~\ref{fig:mollweide-no-threshold} illustrates the pressure evolution of these fields using $T=300$~K as a representative example. At ambient pressure, $\Phi_3(\theta,\phi)$ exhibits a recognizable tetrahedral-like pattern (Fig.~\ref{fig:mollweide-no-threshold}(a)). Compression largely preserves its arrangement while strongly reducing its contrast (Fig.~\ref{fig:mollweide-no-threshold}(b,c)), consistent with the decrease in $S_{\rho}^{\rm ZrCu}(3,\tilde r)$ near the minimum. In comparison, $\Phi_7(\theta,\phi)$ shows only modest changes in both patch arrangement and amplitude (Fig.~\ref{fig:mollweide-no-threshold}(d--f)). These results indicate that compression selectively modifies a weaker angular component while leaving the dominant angular organization largely intact.

\begin{figure}[tbp]
\centering
\includegraphics[width=0.8\linewidth]{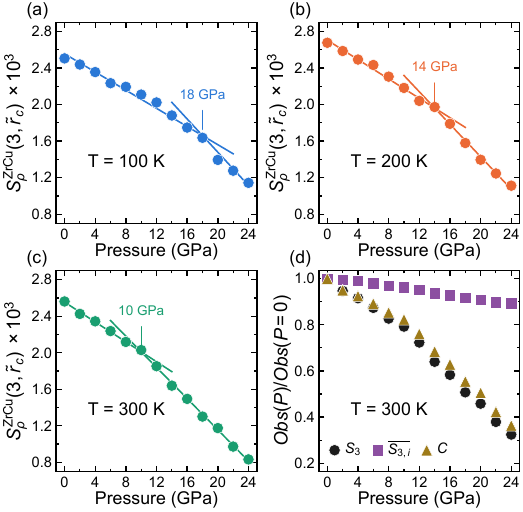}
\caption{
Pressure dependence of third-order angular order of Cu density around Zr centers in the shell $\tilde r=1.60\pm0.10$ during compression. (a)--(c) Global third-order amplitude $S_3$ at $T=100$, $200$, and $300$~K, respectively. The straight lines guide the eye in the low- and high-pressure regimes. Their intersections indicate the approximate kink pressures of $18$, $14$, and $10$~GPa, respectively. (d) Global amplitude $S_3$ (circles), mean local amplitude $\overline{S_{3,i}}$ (squares), and coherence factor $C$ (triangles) at $T=300$~K. Each quantity is normalized by its own value at $P=0$.}
\label{fig:angular-pressure-new}
\end{figure}

As discussed above, the minimum in $S_{\rho}^{\rm ZrCu}(3,\tilde r)$ near $\tilde r=1.6$ deepens under compression. To quantify this change, we focus on the shell $\tilde r=1.60\pm0.10$ and denote the corresponding third-order amplitude by $S_3$. At all three temperatures, $S_3$ decreases with pressure and exhibits a kink (Fig.~\ref{fig:angular-pressure-new}(a--c)), above which the decline is steeper. The markers in these panels indicate the approximate kink pressures: $18$, $14$, and $10$~GPa at $T=100$, $200$, and $300$~K, respectively. The kink thus traces a locus with a negative slope in the $P$--$T$ plane. This trend contrasts with the pressure and temperature dependence of the Cu--Zr second-shell splitting, quantified by $\Delta\tilde r_2=\tilde r_{2(R)}-\tilde r_{2(L)}$, highlighting that the radial density profile and the third-order angular order respond differently to compression.

The decrease in $S_3$ does not by itself show whether the $\ell=3$ component weakens around individual Zr atoms or whether the patterns around different Zr atoms become less similar and therefore reinforce one another less upon averaging. To distinguish the two effects, we construct the time-averaged Cu angular density $\rho_i(\theta,\phi)$ in the selected shell around each Zr center $i$, using the same neighbor-defined reference frames as above. The $\ell=3$ coefficients of this density form the vector $\boldsymbol{\rho}_{3,i}=\{\rho_{3,i}^{m}\}_{m=-3}^{3}$. The corresponding local amplitude and its particle-averaged mean over the $N_{\rm Zr}$ centers included in the local analysis are
\begin{equation}
S_{3,i}=\frac{\|\boldsymbol{\rho}_{3,i}\|}{\sqrt{7}}~, \qquad \overline{S_{3,i}}=\frac{1}{N_{\rm Zr}}\sum_{i=1}^{N_{\rm Zr}} S_{3,i}~.
\end{equation}
We then define the coherence factor
\begin{equation}
C=\frac{S_3}{\overline{S_{3,i}}}~,
\end{equation}
which measures the global third-order signal relative to the mean local amplitude, i.e., a factor characterizes how coherently the local third-order coefficient vectors add across Zr centers when expressed in their respective neighbor-defined frames.

Under compression, as shown in Fig.~\ref{fig:angular-pressure-new}(d), the coherence factor $C$ decreases markedly, closely following the pressure dependence of the global third-order amplitude $S_3$, whereas the mean local amplitude $\overline{S_{3,i}}$ decreases only modestly. Thus, the third-order component remains appreciable around individual Zr centers even as it becomes much weaker in the global Cu angular density. The decrease in the mean overlap between normalized local coefficient vectors (Appendix~\ref{app:local-pattern-overlap}) further indicates that the local third-order patterns add less coherently across Zr centers under compression. These results indicate that the decrease in $S_3$ primarily reflects a loss of consistency among local patterns rather than a comparable weakening of the patterns themselves.

\subsection{Structural Hysteresis}

\begin{figure*}[htbp]
\centering
\includegraphics[width=0.85\linewidth]{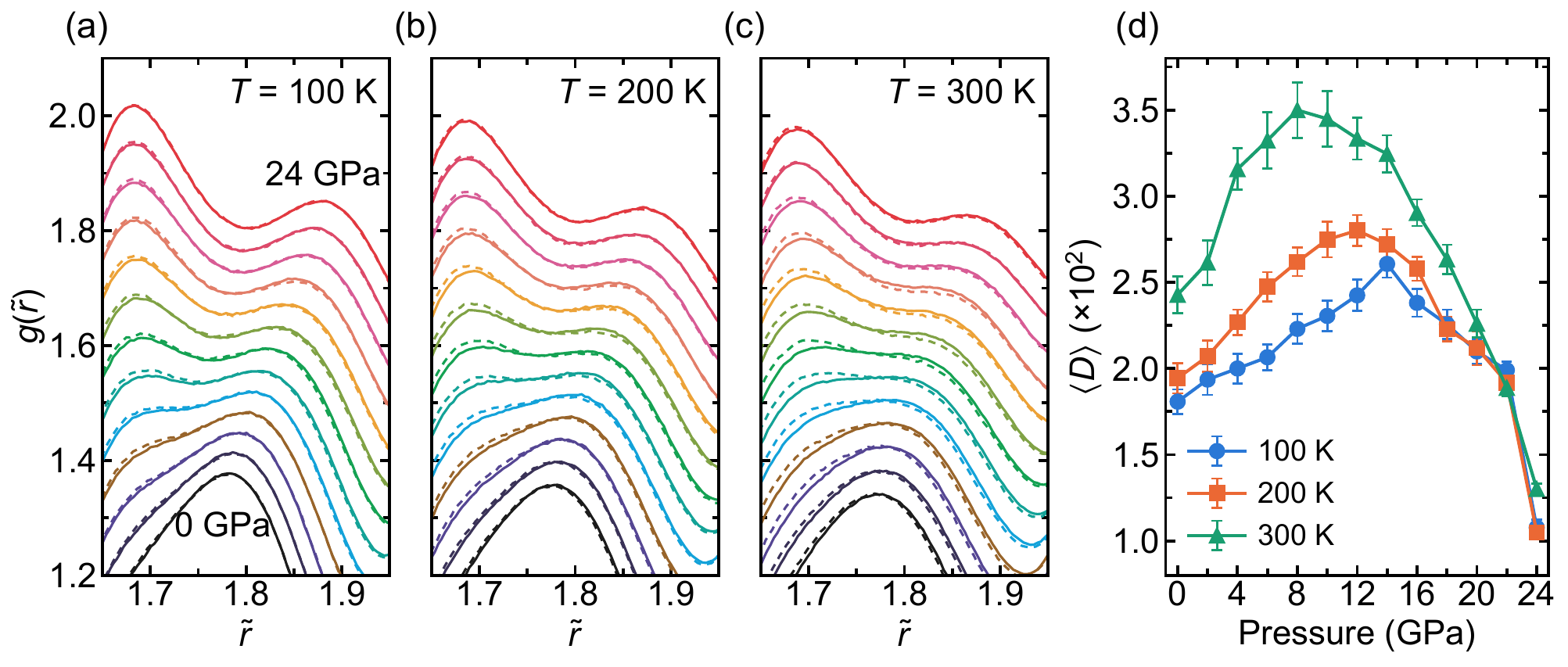}
\caption{Path dependence of the Cu--Zr radial structure under compression and decompression. (a)--(c) Scaled Cu--Zr pair-correlation functions in the second-shell region at $T=100$, $200$, and $300$~K, respectively, averaged over 20 independent samples. Distances are scaled by the first-neighbor peak position $r_1$ at the corresponding temperature, pressure, and path. Curves at successive pressures are offset vertically by $0.05$. Solid and dashed curves denote compression and decompression, respectively, and colors progress from low to high pressure. (d) Area $D(P,T)$ between the two scaled curves over $\tilde r\in[0,4]$, evaluated separately for each sample and then averaged. Error bars indicate the standard error of the mean across the 20 samples.}
\label{fig:gaussian-hysteresis}
\end{figure*}

Having characterized the radial and angular responses to compression, we now ask how much of the compression-induced radial structure persists on decompression. Figures~\ref{fig:gaussian-hysteresis}(a)--(c) compare the scaled Cu--Zr pair-correlation functions on the two paths at matched pressures for $T=100$, $200$, and $300$~K. The curves nearly coincide at $100$~K, differ visibly at $200$~K, and differ more strongly at $300$~K. At intermediate pressures, the shorter-distance feature of the second peak, associated with the $\tilde r_{2(L)}$ branch, is more pronounced on decompression, whether it appears as a shoulder or as a resolved maximum. The persistence of this high-pressure feature on unloading shows that the second-shell structure depends on the pressure history over the time scale of the simulations.

To quantify this path dependence, we compute the area between the two scaled Cu--Zr pair-correlation curves at each temperature and pressure for each independent sample:
\begin{equation}
D(P,T)=\int_0^4 \left|g^{\mathrm{decomp}}(\tilde r;P,T)-g^{\mathrm{comp}}(\tilde r;P,T)\right|\,\mathrm{d}\tilde r.
\end{equation}
The integration interval $0\leq\tilde r\leq4$ is the full reduced-distance range shown in Fig.~\ref{fig:density-scaled-rdf-300k}(c). Thus, $D(P,T)$ quantifies the overall difference between the compression and decompression profiles across the first and subsequent coordination shells. Figure~\ref{fig:gaussian-hysteresis}(d) shows the mean of $D(P,T)$ over the 20 independent samples, with error bars indicating the standard error of the mean. At all three temperatures, the mean $D(P,T)$ is largest at intermediate pressures. Among the sampled pressure points, the maxima occur at $14$, $12$, and $8$~GPa for $T=100$, $200$, and $300$~K, respectively. As temperature increases, the maximum radial path difference grows and shifts to lower pressure.

\begin{figure*}[htbp]
\centering
\includegraphics[width=0.8\linewidth]{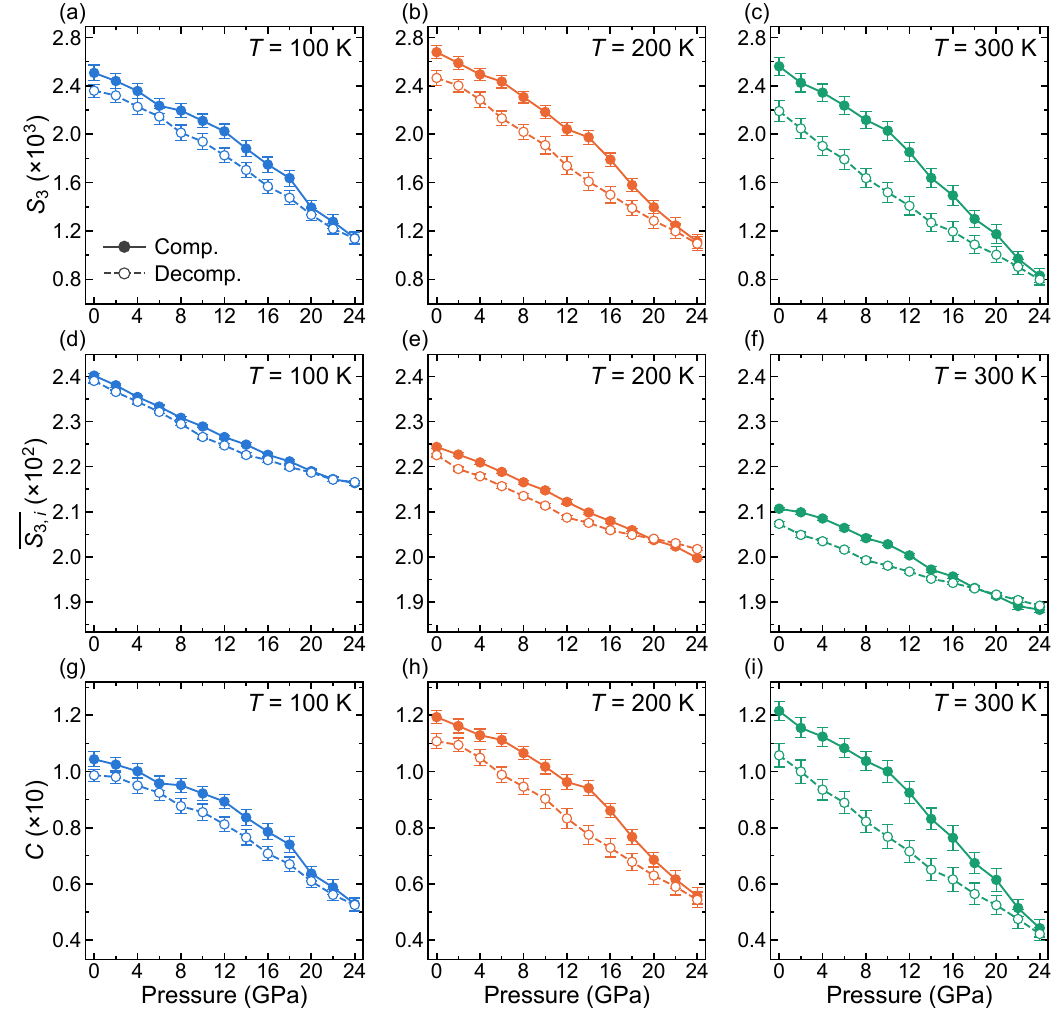}
\caption{Hysteresis of the third-order angular structure of Cu density around Zr centers in the shell $\tilde r=1.60\pm0.10$. Rows show the global third-order amplitude $S_3$ (a--c), the mean local amplitude $\overline{S_{3,i}}$ (d--f), and the coherence factor $C$ (g--i). Columns correspond to $T=100$, $200$, and $300$~K from left to right. Filled circles and solid lines denote compression; open circles and dashed lines denote decompression. The error bar comes from the independent-sample average.}
\label{fig:angular-hysteresis}
\end{figure*}

We next ask whether the third-order angular structure retraces its compression path upon decompression. Figure~\ref{fig:angular-hysteresis} compares the global amplitude $S_3$, the mean local amplitude $\overline{S_{3,i}}$, and the coherence factor $C$ at matched temperatures and pressures. On compression, $S_3$ and $C$ initially decrease gradually and then fall more steeply. On decompression, both recover smoothly, without the distinct change in slope seen on compression, and remain below their compression values over most of the pressure range (Figs.~\ref{fig:angular-hysteresis}(a--c) and (g--i)). The area between the compression and decompression branches increases visibly from $100$ to $300$~K for both quantities.

The mean local amplitude shows a different response (Figs.~\ref{fig:angular-hysteresis}(d--f)). It decreases approximately linearly on compression. On decompression, it recovers slowly near the highest pressure and more rapidly as pressure is lowered, so the branches separate mainly at low and intermediate pressures. Increasing the temperature shifts both branches of $\overline{S_{3,i}}$ toward lower amplitudes, but changes the area between them much less than it does for $S_3$ and $C$. Thus, the temperature dependence of the global angular hysteresis more closely follows the hysteresis of pattern coherence than that of the mean local amplitude.

The angular results complement the radial hysteresis described above. At matched pressures, the decompressed glass retains a more pronounced shorter-distance feature of the Cu--Zr second peak and a weaker global third-order signal. Both radial and angular measures show stronger path dependence at higher temperatures, indicating that the glass retains a temperature-dependent memory of compression on the simulation time scale.


\section{Discussion and Conclusions}

In this work, we find that hydrostatic compression reorganizes medium-range packing in $\mathrm{Cu}_{50}\mathrm{Zr}_{50}$ metallic glass despite smooth macroscopic densification. Scaling distances by the first-neighbor peak position reveals that the second peak of the Cu--Zr pair correlation changes shape and resolves into two maxima, rather than simply shifting with densification. The chemically resolved four-point correlations show that the angular response is selective: the third-order component of the Cu density around Zr centers weakens markedly on the short-distance side of the second shell. In this radial window, the global amplitude $S_3$ and the coherence factor $C$ decrease much more strongly than the mean local amplitude $\overline{S_{3,i}}$. The decrease in the overlap of normalized local coefficient vectors (Appendix~\ref{app:local-pattern-overlap}) further indicates that the local patterns become less similar in their neighbor-defined frames. Thus, the weakening of the global signal is associated mainly with a loss of coherence across Zr centers, while appreciable third-order structure persists around individual centers.

The radial and angular measurements probe different aspects of this rearrangement. Earlier work has shown that the superposition of contributions from different cluster connections can produce a split second peak even in the inherent structures~\cite{ding2015secondneighbor} of an equilibrium metallic supercooled liquid. Peak splitting thus reveals a redistribution of pair distances but does not uniquely identify the underlying motifs. Angular correlations provide valuable information in a new perspective. In compressed silica, angular symmetries in different shells evolve differently with pressure, reflecting a competition between network flexibility and the demands of densification~\cite{zhang2025symmetry}; in amorphous silicon, increasing density weakens tetrahedral organization near the reference motif while other symmetries emerge at larger distances~\cite{zhang2026emergent}. Yuan \emph{et al.} also found that medium-range angular order in packings of nonspherical grains can change rapidly while the first-neighbor structure changes relatively little~\cite{yuan2025amorphous}. While these results show that medium-range structure can adjust to densification in different ways, the common point is that changes in how local environments are organized beyond the first shell can be much more pronounced than changes at shorter distances.

Furthermore, the distinct compression and decompression trajectories show that the medium-range structure retains a memory of its pressure history~\cite{keim2019memory}. At matched pressures and temperatures, the shorter-distance feature of the Cu--Zr second shell is more pronounced on decompression over an intermediate pressure range, indicating that this shell partly retains the packing established under compression. The separation between the two paths grows with temperature in both the radial correlations and the angular measures $S_3$ and $C$, whereas the hysteresis of the mean local third-order amplitude changes much less. The angular memory is therefore more evident in the coherence among local patterns than in their mean strength. This sensitivity to pressure history is related to a broader finding in metallic glasses: thermal and mechanical treatments can change their degree of relaxation and, under suitable conditions, produce rejuvenation~\cite{ketov2015rejuvenation,pan2018extreme,cui2022rejuvenation,sayad2023mechanical}. In particular, studies of pressure-assisted annealing and mobility-dependent structural evolution highlight the role of the loading and thermal protocols in determining which amorphous structures are reached~\cite{shen2025pressure,shen2026mobility}. An important next step is to identify the relaxation processes that govern structural recovery upon decompression. Measuring overlap fluctuations between independently evolved copies of the same glass during pressure cycling would provide a way to test whether the observed memory is related to the marginal stability associated with the Gardner transition~\cite{seguin2016experimental,jin2017exploring,scalliet2017absence, urbani2017shear, geirhos2018johari}.

Combining first-neighbor-scaled pair correlations with chemically resolved four-point correlations thus provides a microscopic framework for uncovering candidate polyamorphic rearrangements that are masked by smooth macroscopic densification. The radial splitting, the change in the pressure dependence of angular pattern, and the temperature-dependent structural memory also hold implications for identifying regions of the glassy $P$--$T$ plane in which to search for a possible polyamorphic transition line, and testing how these signatures depend on the loading protocol and observation time is a next step toward establishing whether such a line exists.

\begin{acknowledgments}
Z.W.W. thanks Y. Jin for fruitful discussion. This work was supported by the National Natural Science Foundation of China (Grants No.~12474184 and No.~11804027). Z.W.W. acknowledges financial support from the China Scholarship Council during part of this work.
\end{acknowledgments}






\appendix

\section{Pressure dependence of scaled radial peak positions}
\label{app:scaled-rdf-peak-positions}

\begin{figure*}[htbp]
\centering
\includegraphics[width=0.8\linewidth]{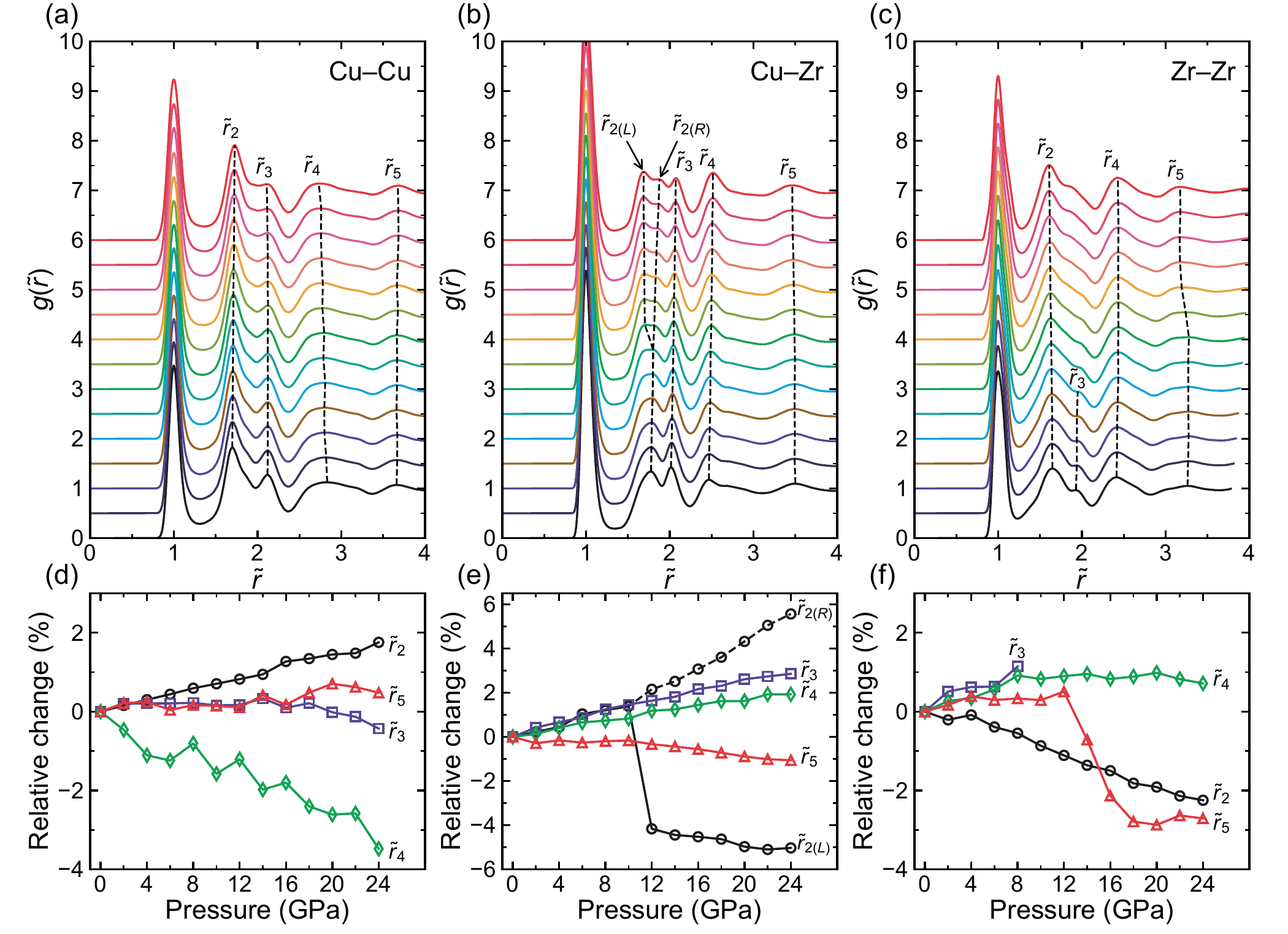}
\caption{Pressure evolution of the scaled partial pair correlation functions and their peak positions at $300$~K. (a)--(c) Partial $g(\tilde r)$ for Cu--Cu, Cu--Zr, and Zr--Zr pairs, respectively, with $\tilde r=r/r_1$ and $r_1$ the first-neighbor peak position of the corresponding partial RDF. Curves are offset vertically for clarity. Dashed guides track local maxima identified within the respective peak windows. For the split Cu--Zr second peak, the two maxima were identified manually in the unscaled coordinate $r$ and then converted to $\tilde r$. (d)--(f) Percentage changes in the scaled peak positions relative to zero pressure, $100\%\times[\tilde r_i(P)-\tilde r_i(0)]/\tilde r_i(0)$, for the same three pair types.}
\label{fig:supp-300k-peakpos-relative-change}
\end{figure*}

Figure~\ref{fig:supp-300k-peakpos-relative-change} shows how the partial PCFs and their peak positions evolve under compression at $T=$300~K. Throughout this work, we obtain $r_1$ by fitting a Gaussian to the first peak of the ensemble-averaged RDF at each state point, with separate fits for the total and each partial PCF. Rescaling distances by the corresponding $r_1$ factors out the contraction of the first-neighbor distance and reveals changes in the positions of more distant shells relative to that length scale. The peak positions are listed in Tables~\ref{tab:supp-300k-cucu-peaks}--\ref{tab:supp-300k-zrzr-peaks}. The scaled Cu--Cu peak positions change only modestly, with the second peak shifting slightly to larger $\tilde r$. The Cu--Zr second peak shows the clearest change in shape: it broadens and first resolves into two maxima at the sampled pressure of $12$~GPa. In the Zr--Zr PCF, the third peak broadens until its position can no longer be assigned reliably at higher pressures, while the fifth peak shifts with pressure. Among the three partial PCFs, the Cu--Zr second shell shows the clearest radial signature of the pressure-induced reorganization of medium-range packing.

\begin{table*}[htbp]
   \centering
   \begin{minipage}{0.9\textwidth}
       \caption{First-neighbor peak position $r_1$ and scaled peak positions $\tilde r_i=r_i/r_1$ of the Cu--Cu partial PCF in $\mathrm{Cu}_{50}\mathrm{Zr}_{50}$ glass under compression at $300$~K. Values of $r_1$ are given in \AA; the scaled positions are dimensionless.}
       \label{tab:supp-300k-cucu-peaks}
       \begin{tabular*}{\linewidth}{@{\extracolsep{\fill}}lccccc@{}}
            \hline \hline
             & $r_1$ & $\tilde r_2$ & $\tilde r_3$ & $\tilde r_4$ & $\tilde r_5$ \\
             \hline
               0 GPa & 2.592 & 1.697 & 2.118 & 2.831 & 3.659 \\
            2 GPa & 2.582 & 1.700 & 2.122 & 2.818 & 3.667 \\
            4 GPa & 2.573 & 1.702 & 2.122 & 2.800 & 3.668 \\
            6 GPa & 2.563 & 1.705 & 2.122 & 2.796 & 3.661 \\
            8 GPa & 2.554 & 1.707 & 2.122 & 2.809 & 3.665 \\
            10 GPa & 2.545 & 1.709 & 2.121 & 2.787 & 3.665 \\
            12 GPa & 2.536 & 1.711 & 2.121 & 2.797 & 3.663 \\
            14 GPa & 2.527 & 1.713 & 2.125 & 2.775 & 3.674 \\
            16 GPa & 2.519 & 1.719 & 2.120 & 2.780 & 3.666 \\
            18 GPa & 2.511 & 1.720 & 2.122 & 2.763 & 3.677 \\
            20 GPa & 2.503 & 1.722 & 2.117 & 2.757 & 3.685 \\
            22 GPa & 2.496 & 1.722 & 2.115 & 2.758 & 3.682 \\
            24 GPa & 2.490 & 1.727 & 2.109 & 2.733 & 3.677 \\
            \hline \hline
        \end{tabular*}
    \end{minipage}
\end{table*}

\begin{table*}[htbp]
   \centering
   \begin{minipage}{0.9\textwidth}
       \caption{First-neighbor peak position $r_1$ and scaled peak positions $\tilde r_i=r_i/r_1$ of the Cu--Zr partial PCF in $\mathrm{Cu}_{50}\mathrm{Zr}_{50}$ glass under compression at $300$~K. Once the two second-shell maxima are resolved, their positions on the shorter- and longer-distance sides are denoted by $\tilde r_{2(L)}$ and $\tilde r_{2(R)}$, respectively. Values of $r_1$ are given in \AA; the scaled positions are dimensionless.}
       \label{tab:supp-300k-cuzr-peaks}
       \begin{tabular*}{\linewidth}{@{\extracolsep{\fill}}lccccc@{}}
            \hline \hline
             & $r_1$ & $\tilde r_2$ & $\tilde r_3$ & $\tilde r_4$ & $\tilde r_5$ \\
            \hline
            0 GPa & 2.825 & 1.777 & 2.014 & 2.467 & 3.501 \\
            2 GPa & 2.813 & 1.781 & 2.023 & 2.471 & 3.491 \\
            4 GPa & 2.801 & 1.785 & 2.028 & 2.478 & 3.496 \\
            6 GPa & 2.790 & 1.795 & 2.032 & 2.484 & 3.492 \\
            8 GPa & 2.780 & 1.799 & 2.040 & 2.486 & 3.494 \\
            10 GPa & 2.769 & 1.802 & 2.044 & 2.488 & 3.495 \\
            12 GPa & 2.760 & 1.703, 1.815 & 2.047 & 2.497 & 3.490 \\
            14 GPa & 2.750 & 1.698, 1.822 & 2.051 & 2.498 & 3.486 \\
            16 GPa & 2.741 & 1.697, 1.832 & 2.058 & 2.503 & 3.482 \\
            18 GPa & 2.732 & 1.695, 1.841 & 2.061 & 2.507 & 3.476 \\
            20 GPa & 2.724 & 1.689, 1.854 & 2.067 & 2.507 & 3.470 \\
            22 GPa & 2.716 & 1.686, 1.867 & 2.069 & 2.515 & 3.466 \\
            24 GPa & 2.708 & 1.688, 1.876 & 2.072 & 2.515 & 3.464 \\
            \hline \hline
        \end{tabular*}
    \end{minipage}
\end{table*}

\begin{table*}[htbp]
   \centering
   \begin{minipage}{0.9\textwidth}
       \caption{First-neighbor peak position $r_1$ and scaled peak positions $\tilde r_i=r_i/r_1$ of the Zr--Zr partial PCF in $\mathrm{Cu}_{50}\mathrm{Zr}_{50}$ glass under compression at $300$~K. A dash indicates that broadening precludes a reliable assignment of the third peak position. Values of $r_1$ are given in \AA; the scaled positions are dimensionless.}
       \label{tab:supp-300k-zrzr-peaks}
       \begin{tabular*}{\linewidth}{@{\extracolsep{\fill}}lccccc@{}}
            \hline \hline
            & $r_1$ & $\tilde r_2$ & $\tilde r_3$ & $\tilde r_4$ & $\tilde r_5$ \\
            \hline
            0 GPa & 3.173 & 1.647 & 1.928 & 2.413 & 3.261 \\
            2 GPa & 3.146 & 1.643 & 1.938 & 2.419 & 3.266 \\
            4 GPa & 3.124 & 1.645 & 1.940 & 2.421 & 3.274 \\
            6 GPa & 3.103 & 1.640 & 1.940 & 2.426 & 3.271 \\
            8 GPa & 3.085 & 1.638 & 1.950 & 2.435 & 3.272 \\
            10 GPa & 3.068 & 1.633 & -- & 2.433 & 3.270 \\
            12 GPa & 3.051 & 1.629 & -- & 2.434 & 3.277 \\
            14 GPa & 3.035 & 1.624 & -- & 2.436 & 3.238 \\
            16 GPa & 3.021 & 1.622 & -- & 2.433 & 3.191 \\
            18 GPa & 3.008 & 1.617 & -- & 2.434 & 3.170 \\
            20 GPa & 2.996 & 1.615 & -- & 2.436 & 3.167 \\
            22 GPa & 2.985 & 1.612 & -- & 2.433 & 3.175 \\
            24 GPa & 2.975 & 1.610 & -- & 2.430 & 3.173 \\
            \hline \hline
        \end{tabular*}
    \end{minipage}
\end{table*}

\clearpage

\section{Overlap of local third-order angular patterns}
\label{app:local-pattern-overlap}

\begin{figure}[htbp]
\centering
\includegraphics[width=0.7\linewidth]{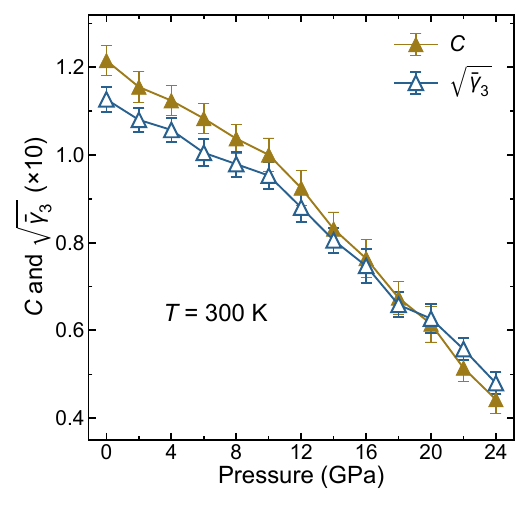}
\caption{Pressure dependence of the local third-order pattern overlap and the coherence factor at $T=300$~K. The quantity $\sqrt{\overline{\gamma}_3}$ is the square root of the mean signed overlap between distinct pairs of normalized third-order coefficient vectors. The coherence factor $C$ is shown for comparison. Both quantities are plotted as calculated, without division by their respective values at $P=0$, in contrast to Fig.~\ref{fig:angular-pressure-new}(d).}
\label{fig:supp-300K-c_and_sqrt_gamma.pdf}
\end{figure}

To compare the third-order angular patterns without regard to their amplitudes, we normalize the coefficient vector of each Zr center with a nonzero local amplitude, $\hat{\boldsymbol{\rho}}_{3,i}=\boldsymbol{\rho}_{3,i}/\|\boldsymbol{\rho}_{3,i}\|$. The overlap $\hat{\boldsymbol{\rho}}_{3,i}^{\dagger}\hat{\boldsymbol{\rho}}_{3,j}$ compares the patterns around centers $i$ and $j$ as expressed in their respective neighbor-defined frames. This inner product is real because the coefficient vectors describe real angular densities and include all components from $m=-3$ to $m=3$. For each glass sample, we average the signed overlaps over all distinct pairs of contributing centers:
\begin{equation}
\overline{\gamma}_3=
\frac{2}{n_{\rm Zr}(n_{\rm Zr}-1)}
\sum_{i<j}\hat{\boldsymbol{\rho}}_{3,i}^{\dagger}\hat{\boldsymbol{\rho}}_{3,j},
\end{equation}
where $n_{\rm Zr}$ is the number of Zr centers in that sample with nonzero coefficient vectors. Identical normalized patterns give an overlap of unity, whereas negative overlaps indicate oppositely signed patterns. The decrease in $\sqrt{\overline{\gamma}_3}$ with pressure shows that the local third-order patterns become less similar even after their amplitudes have been removed, consistent with the decrease in $C$ discussed in the main text. For the sake of comparison we include in Fig.~\ref{fig:supp-300K-c_and_sqrt_gamma.pdf} the corresponding original data of the coherent factor $C$ too.

\bibliography{polyamorphism}
\end{document}